\documentclass[aps,prb,reprint,superscriptaddress,nofootinbib]{revtex4-2}
\usepackage{graphicx,epsfig}
\usepackage{times}
\usepackage{graphics,dcolumn,bm,float}
\usepackage{amssymb,amsmath,rotate,color,dsfont}
\usepackage{xcolor}
\usepackage[breaklinks,colorlinks=true,urlcolor=blue,citecolor=red,linkcolor=blue]{hyperref}
\usepackage[T1]{fontenc}
\usepackage{soul}
\usepackage{float}

\begin{document}
\unitlength 1 cm
\newcommand{\be}{\begin{equation}}
\newcommand{\ee}{\end{equation}}
\newcommand{\bearr}{\begin{eqnarray}}
\newcommand{\eearr}{\end{eqnarray}}
\newcommand{\nn}{\nonumber}
\newcommand{\vpdag}{{\vphantom{\dagger}}}
\newcommand{\vecr}{\vec{r}}
\newcommand{\bs}{\boldsymbol}
\newcommand{\up}{\uparrow}
\newcommand{\dn}{\downarrow}
\newcommand{\cdag}{c^{\dagger}}
\renewcommand{\c}{c^{\vphantom{\dagger}}}
\newcommand{\n}{n^{\vphantom{\dagger}}}
\newcommand{\fdag}{f^{\dagger}}
\newcommand{\f}{f^{\vphantom{\dagger}}}
\newcommand{\gdag}{g^{\dagger}}
\newcommand{\g}{g^{\vphantom{\dagger}}}
\newcommand{\la}{\langle}
\newcommand{\ra}{\rangle}
\newcommand{\sgn}{\text{sgn}}
\renewcommand{\r}{\boldsymbol{r}}
\renewcommand{\d}{\boldsymbol{d}}
\newcommand{\K}{\boldsymbol{K}}
\renewcommand{\Pi}{\boldsymbol{\pi}}

\newcommand{\inactiveref}[1]{\textcolor{blue}{\ref*{#1}}}
\newcommand{\bseq}{\begin{subequations}}
\newcommand{\eseq}{\end{subequations}}

\definecolor{red}{rgb}{1.0,0.0,0.0}
\definecolor{green}{rgb}{0.0,1.0,0.0}
\definecolor{blue}{rgb}{0.0,0.0,1.0}

\newcommand{\red}[1]{\textcolor{red}{#1}}
\newcommand{\violet}[1]{\textcolor{violet}{#1}}
\newcommand{\blue}[1]{\textcolor{blue}{#1}}

\title{Staggered valence-bond solid in weakly coupled ionic Hubbard chains}

\author{Mohammad Ghasemi-Noureyni}
\altaffiliation{These authors contributed equally to this work.}

\author{Kimia Rostami}
\altaffiliation{These authors contributed equally to this work.}

\author{Reza Ajam}
\altaffiliation{These authors contributed equally to this work.}

\author{Mohsen Hafez-Torbati}
\email{m.hafeztorbati@gmail.com}
\affiliation{Department of Physics, Shahid Beheshti University, 1983969411 Tehran, Iran}

\begin{abstract}
The one-dimensional ionic Hubbard model (1D IHM) at half-filling is known to host an intermediate
two-fold degenerate spontaneously dimerized insulator separating the band insulator (BI) at weak
and the quasi-long-range-ordered Mott insulator (MI) at strong Hubbard interactions.
Here, we analyze the quasi-1D model for intermediate interaction strengths and show how a weak
interchain coupling lifts the macroscopic degeneracy of independent spontaneously dimerized chains
and stabilizes a staggered valence-bond solid (VBS). Our strategy to characterize the intermediate phase with no {\it ad hoc} assumption relies on mapping out the momentum-resolved excitation spectrum of the model in the BI phase close to the quantum critical point, using a renormalization approach based on continuous unitary transformations. The staggered VBS emerges as a Bose-Einstein condensate of a singlet bound state at total momentum $(\pi,\pi)$ formed in the BI phase. Our findings provide a mechanism for the ferroelectric and antiferroelectric ordering observed in mixed-stack organic charge-transfer complexes and point to the possible realization of multiferroicity and deconfined quantum criticality in these compounds.
\end{abstract}

\maketitle

\section{Introduction}
Strong electronic correlations in solid-state materials can give rise to quantum phase transitions and the emergence of novel quantum states of matter. Prominent examples include the Mott metal-insulator transition \cite{Imada1998} and high-temperature superconductivity in transition metal oxides \cite{Lee2006}. Paramagnetic Mott insulators such as valence-bond solids \cite{Sachdev2008} and quantum spin liquids \cite{Zhou2017} represent other exotic quantum states, where strong quantum fluctuations, usually due to lattice frustration, prevent magnetic ordering down to zero temperature.

A powerful playground to search for novel quantum phases is offered by systems that host competing mechanisms.
In regions where different mechanisms---each supporting rather conventional phases---are balanced, exotic phenomena are expected to dominate the physics. The IHM serves as a paradigm for studying the band-to-Mott-insulator transition and is particularly interesting in this respect. The model was introduced \cite{Nagaosa1986a} as a prototype to describe the neutral-to-ionic phase transition observed in mixed-stack organic charge-transfer salts \cite{Torrance1981a}. These compounds are mostly quasi-1D crystals \cite{Nagaosa1986a,Sunami2021} and exhibit intriguing phenomena such as ferroelectric and antiferroelectric ordering \cite{Horiuchi2015,Horiuchi2003,Kobayashi2012}, fractional excitations \cite{Sunami2022,Takehara2019,Sunami2018},
and a dimer-liquid state proposed in tetrathiafulvalene-$p$-chloranil (TTF-CA)
at high temperatures and pressures
\cite{Sunami2018,Masino2007,Lemee-Cailleau1997}.

The IHM at half-filling in one dimension has been extensively investigated by different methods such as bosonization \cite{Fabrizio1999,Aligia2005}, quantum Monte Carlo \cite{Wilkens2001}, density matrix renormalization group (DMRG) \cite{Manmana2004,Kampf2003,Zhang2003,Tincani2009}, and continuous unitary transformations \cite{Hafez-Torbati2014,Hafez2015}, suggesting the existence of an intermediate phase characterized by spontaneous dimerization between the BI at weak and the quasi-long-range-ordered MI at strong Hubbard interactions.
Superlattice modulation spectroscopy in ultracold atomic gases is proposed as a detection technique for the spontaneously dimerized phase \cite{Loida2017}. In two dimensions, despite various studies employing different methods, the nature of the intermediate phase(s) remains controversial \cite{Garg2006,Byczuk2009,Paris2007,Bouadim2007,Kancharla2007,Hafez-Torbati2016}.

\begin{figure}[t]
  \centering
  \includegraphics[width=0.82\columnwidth,angle=0]{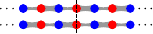}
  \caption{Schematic representation of the two-fold degeneracy of the spontaneously dimerized ionic Hubbard chain.
  The degeneracy arises from the spontaneous breaking of reflection symmetry about a lattice site,
  indicated by a vertical dashed line.}
  \label{fig:sdi}
\end{figure}

The two-fold degeneracy of the spontaneously dimerized chain (cf. Fig. \ref{fig:sdi}) renders the quasi-1D system a compelling platform for theoretical investigation. The BI phase at weak Hubbard $U$ is trivially robust against interchain coupling. At strong Hubbard interactions, the staggered potential is an irrelevant perturbation and the model can be mapped to the Heisenberg model \cite{Nagaosa1986a}, for which an infinitesimal interchain interaction is known to induce N\'eel antiferromagnetic (AF) order \cite{Affeck1994,Kim2000,Sandvik1999,Raczkowski2013}. The intermediate interaction regime, however, is challenging and is expected to exhibit rich physics, since independent spontaneously dimerized chains possess macroscopic ground-state degeneracy. We aim to uncover the nature of the intermediate phase as the interchain coupling is switched on. An unbiased approach, making no \textit{ad hoc} assumption about the symmetries of the phase, is crucial for this purpose.

We map out the momentum-resolved excitation spectrum of the quasi-1D IHM at $T=0$ in the BI phase close to the quantum critical point using a renormalization method based on the continuous unitary transformations (CUT) \cite{Krull2012}. In constructing the 2D structure from the 1D chains, we consider both possible resulting staggered potentials: checkerboard and stripe. In the limit of weak interchain coupling, the results for both cases indicate that the transition to the intermediate phase upon increasing the Hubbard interaction is driven by the condensation of a singlet bound state at the total momentum $\K=\Pi:=(\pi,\pi)$. The spin and momentum quantum numbers of this bosonic excitation signal the paramagnetic nature and the staggered dimerization pattern of the condensed phase. The symmetries of the intermediate phase are thus determined without any prior assumption. We describe the condensed phase using a BCS-type mean-field theory and confirm explicitly the stabilization of a staggered VBS. We show that as the isotropic limit is approached, the minimum of the singlet bound
state moves from $\K=(\pi,\pi)$ to $(0,0)$ for the checkerboard potential, while for the stripe potential the singlet bound state disappears
from the spectrum.

\section{Model and method}

In this section, we introduce the quasi-1D IHM, derive a representation for the Hamiltonian in the quasiparticle (QP) picture in the BI phase near the critical region, and discuss a systematic mapping of the Hamiltonian to an effective model using the CUT method \cite{Krull2012}. In the effective model, sectors containing up to two QPs are decoupled from sectors involving higher numbers of QPs. The excitation spectrum, including the one-particle dispersion and the two-particle bound states,
in the BI phase is thus easily accessed \cite{Hafez-Torbati2014,Hafez-Torbati2016}.

\begin{figure}[t]
  \centering
  \includegraphics[width=0.75\columnwidth,angle=0]{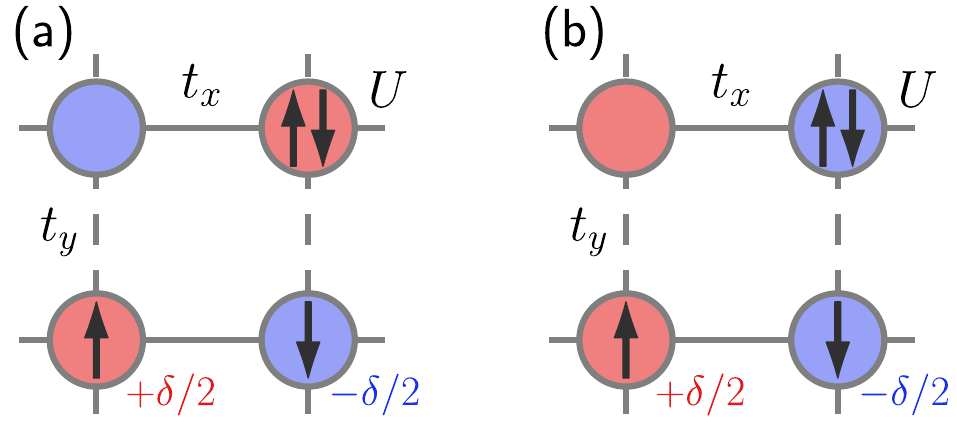}
  \caption{Schematic representation of the quasi-1D ionic Hubbard model in Eq. \eqref{eq:ihm}
  with the staggered checkerboard (a) and the staggered stripe (b) potential. The hopping along a chain
  is denoted by $t_x$ and between chains by $t_y$.}
  \label{fig:ihm}
\end{figure}

The quasi-1D IHM in the electron-hole symmetric form reads
\begin{align}
H=& \frac{\delta}{2}\sum_{\r,\sigma} \xi_{\r}^{\vphantom{\dagger}} \n_{\r,\sigma}
+U\sum_{\r} \left( \n_{\r,\up}-\frac{1}{2} \right) \left(\n_{\r,\dn}-\frac{1}{2} \right) \nn \\
&+\sum_{\r, \sigma} (t_x \cdag_{\r+\hat{x},\sigma}\c_{\r,\sigma} + t_y \cdag_{\r+\hat{y},\sigma}\c_{\r,\sigma}
+{\rm H.c.}) \ ,
\label{eq:ihm}
\end{align}
where the sum over $\r:=x\hat{x}+y\hat{y}$ spans the square lattice with the distance between the neighboring sites
chosen as the unit of length,
$\cdag_{\r,\sigma}$ $(\c_{\r,\sigma})$ is the electron creation (annihilation) operator at site $\r$ with spin $\sigma$, and
$\n_{\r,\sigma} := \cdag_{\r,\sigma}\c_{\r,\sigma}$ is the occupation operator. The first term represents the
staggered potential with $\xi_{\r}=(-1)^{x+y}$ for the checkerboard and $\xi_{\r}=(-1)^{x}$ for the stripe pattern.
The second term is the Hubbard interaction, and the third term is the NN hopping with the intrachain $t_x$ and
the interchain $t_y$ hopping parameters. The Hamiltonian in Eq. \eqref{eq:ihm} is schematically depicted in Figs. \ref{fig:ihm}(a) and \ref{fig:ihm}(b) for the staggered checkerboard and staggered stripe potentials, respectively.

To express the Hamiltonian in the QP picture in the BI phase, we apply an electron-hole transformation
$\c_{\r,\sigma} \to h^{\dagger}_{\r,\sigma}$ on the lower-energy sublattice. We unify the representation of the electron
$\c_{\r,\sigma}$
and the hole
$h^{\vphantom{dagger}}_{\r,\sigma}$
operators by the new fermion operator $\f_{\r,\sigma}$. The Hamiltonian acquires full translational symmetry
upon applying the local gauge transformation
$\fdag_{\r,\sigma} \to e^{i(x+y)\frac{\pi}{2}}e^{-i\frac{\pi}{4}} \fdag_{\r,\sigma}$ for the staggered checkerboard potential and
$\fdag_{\r,\sigma} \to e^{i\pi xy} e^{i(x+y)\frac{\pi}{2}}e^{-i\frac{\pi}{4}} \fdag_{\r,\sigma}$ for the staggered stripe potential.
The final Hamiltonian reads
\begin{align}
\label{eq:ihm:qp}
H\!=\frac{U\!-\!2\delta}{4}\sum_{\r} \mathds{1}&+ \frac{\delta-U}{2}\sum_{\r,\sigma} \fdag_{\r,\sigma}\f_{\r,\sigma} \nn \\
&+U\sum_{\r} \fdag_{\r,\up}\fdag_{\r,\dn}\f_{\r,\dn}\f_{\r,\up} \nn \\
&+t_x\sum_{\r,\sigma} \left( \fdag_{\r,\sigma}\fdag_{\r+\hat{x},\sigma}\! +\!{\rm H.c.} \right)\!+\!H_{t_y} \ ,
\end{align}
where the interchain coupling term $H_{t_y}$ is given by
\begin{subequations}
 \be
 \label{eq:ty:c}
 H_{t_y}=t_y\sum_{\r,\sigma} \left( \fdag_{\r,\sigma}\fdag_{\r+\hat{y},\sigma}+{\rm H.c.} \right)
 \ee
 for the staggered checkerboard potential and by
\be
 \label{eq:ty:s}
 H_{t_y}={ i}t_y\sum_{\r,\sigma} \left( \fdag_{\r,\sigma}\f_{\r+\hat{y},\sigma} -{\rm H.c.} \right)
 \ee
 \end{subequations}
 for the staggered stripe potential.
 The different representations for $H_{t_y}$ in Eqs. \eqref{eq:ty:c} and \eqref{eq:ty:s} are due to the fact that the interchain electron hopping for the checkerboard potential connects different sublattices, while for the stripe potential it connects the same sublattices, see Fig. \ref{fig:ihm}. Therefore, the electron hopping operator along the $y$ direction in the QP representation appears as a Bogoliubov term for the checkerboard potential, but remains a hopping term for the stripe potential. The imaginary prefactor in Eq. \eqref{eq:ty:s} stems from the local gauge transformation.

A few remarks are in order. Due to the electron-hole transformation, the spin ${\bf S}_{\r}$ and the density
$\n_{\r,\sigma}$ operators on the
lower-energy sublattice transform as
\be
(S^x_{\r},S^y_{\r},S^z_{\r},\n_{\r,\sigma}) \to (-S^x_{\r},+S^y_{\r},-S^z_{\r},1-\n_{\r,\sigma}) \ .
\ee
As a result, for instance, the singlet state of an electron-hole pair differs from the conventional form.
This is apparent from the Bogoliubov terms in Eqs. \eqref{eq:ihm:qp} and \eqref{eq:ty:c}, which create (annihilate) a
singlet pair of QPs on neighboring sites.

Furthermore, one notes that the order parameter of the staggered VBS
$\mathcal{D}=\frac{1}{N}\sum_{\r} (-1)^{x+y} \la \cdag_{\r,\sigma} \c_{\r+\hat{x},\sigma}+{\rm H.c.}\ra$
after the electron-hole and local gauge transformations takes the form
\be
\label{eq:vbs}
\mathcal{D}=\frac{1}{N}\sum_{\r} (-1)^{x+y} \la \fdag_{\r,\sigma} \fdag_{\r+\hat{x},\sigma}+{\rm H.c.}\ra \ ,
\ee
where $N$ denotes the number of lattice sites.

The interesting physics of the IHM occurs in the critical region $\delta \sim U$ where neither the Hubbard $U$ nor the
staggered potential $\delta$ dominates to stabilize a conventional state. We focus on the limit $\delta \sim U \gg t_x,t_y$.
In this limit, the subspace with a finite number of double occupancies of QPs lies high in energy and the low-energy
physics is governed primarily by the subspace with no double occupancy of QPs. The low-energy Hamiltonian in terms of the hardcore fermion
operator $\gdag_{\r,\sigma}:=|\sigma \ra_{\r}^{\vphantom{\dagger}}\phantom{|}_{\r}^{\vphantom{\dagger}}\la 0 |$
is given by \cite{Hafez-Torbati2014}
\begin{align}
\label{eq:ihm:qp:g}
\mathcal{H}\!=\frac{U\!-\!2\delta}{4}\sum_{\r} \mathds{1}&+ \frac{\delta-U}{2}\sum_{\r,\sigma} \gdag_{\r,\sigma}\g_{\r,\sigma} \nn \\
&+t_x\sum_{\r,\sigma}\! \left( \gdag_{\r,\sigma}\gdag_{\r+\hat{x},\sigma}\! +\!{\rm H.c.} \right)\!+\!\mathcal{H}_{t_y} \ ,
\end{align}
with
\begin{subequations}
\be
\label{eq:ty:c:g}
 \mathcal{H}_{t_y}=t_y\sum_{\r,\sigma} \left( \gdag_{\r,\sigma}\gdag_{\r+\hat{y},\sigma}+{\rm H.c.} \right)
\ee
for the checkerboard potential and
 \be
 \label{eq:ty:s:g}
 \mathcal{H}_{t_y}={ i}t_y\sum_{\r,\sigma} \left( \gdag_{\r,\sigma}\g_{\r+\hat{y},\sigma} -{\rm H.c.} \right)
 \ee
 \end{subequations}
for the stripe potential. This is equivalent to removing the doubly occupied states from the higher-energy sublattice
and the empty states from the lower-energy sublattice in the original electron representation. The low-energy
Hamiltonian can also be expressed as an effective spin-$1$ model \cite{Tincani2009}.
Similar to the derivation of the $t$-$J$ model from the Hubbard model \cite{Fazekas1999},
one can decouple the low-energy subspace from the high-energy subspace perturbatively by a unitary transformation \cite{Aligia2005,Batista2004}.
However, in view of the minute differences in the position of the transition points obtained in one dimension for the full Hamiltonian
\cite{Manmana2004,Hafez-Torbati2014} and for the low-energy Hamiltonian \cite{Tincani2009,Hafez2015}, this does not appear necessary.
For the hopping parameter $t=0.05\delta$ in one dimension, the DMRG analysis suggests the position of the transition point
from the BI to the spontaneously dimerized insulator at $U \simeq 1.069\delta$ for the full Hamiltonian \cite{Manmana2004} and at $U \simeq 1.065\delta$ for the low-energy Hamiltonian \cite{Tincani2009}.

\begin{figure}[t]
  \centering
  \includegraphics[width=0.9\columnwidth,angle=0]{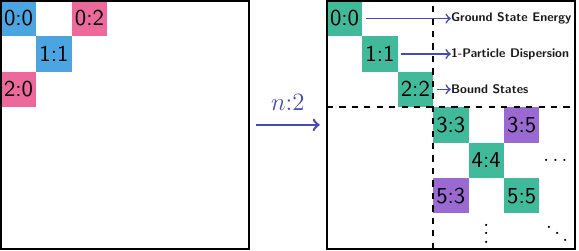}
  \caption{Schematic representation of the mapping of the Hamiltonian in Eq. \eqref{eq:ihm:qp:g} to an effective model by the reduced generator \mbox{$n\!:\!2$}. A block \mbox{$i\!:\!j$} displays the parts of the Hamiltonian with $i$ creation and $j$ annihilation fermionic operators. In the effective model, the zero-, one-, and two-quasiparticle sectors are decoupled from sectors involving a higher number of quasiparticles. This allows access to the ground-state energy, the one-particle dispersion, and the description of binding phenomena.}
  \label{fig:n2}
\end{figure}

The CUT introduces a systematic approach for deriving desired effective Hamiltonians \cite{Wegner1994}.
The unitary mapping of the original Hamiltonian $H$ to the effective Hamiltonian $H_{\rm eff}$
is not carried out in a single step, but rather in a
continuous manner. The transformed Hamiltonian depends on the flow parameter $\ell$ and obeys the Heisenberg-like flow equation
$\partial_{\ell} H(\ell)=[ \eta(\ell),H(\ell)]$ with the initial condition $H(\ell)\big{|}_{\ell=0}=H$. The desired effective Hamiltonian is
achieved in the limit $\ell \to \infty$, $H_{\rm eff}=H(\ell)\big{|}_{\ell \to \infty}$.
The generator $\eta(\ell)$ determines the essence of the transformation \cite{Wegner1994}. One can choose, for example, the particle-conserving generator \cite{Uhrig1998,Mielke1998,Knetter2000}
to fully block-diagonalize
the effective Hamiltonian in terms of the number of QPs or the reduced generator \cite{Fischer2010} to decouple just the first few QP sectors
from the rest.  We employ the reduced generator $\mathord{n\!:\!2}$ which decouples the zero-, one-, and two-QP sectors from all higher
QP sectors \cite{Fischer2010}, see Fig. \ref{fig:n2}.
This maps the many-body ground state to the vacuum of QPs. The one-particle dispersion is obtained analytically
by a Fourier transformation, and the two-particle excitation spectrum is accessed by diagonalizing the
effective Hamiltonian in the two-QP basis
\be
\label{eq:2qp}
| \K, \d \ra^{S,M}=\frac{1}{\sqrt{N}} \sum_{\r} e^{i\K\cdot \left(\r +\frac{\d}{2} \right) }
| \r, \r+\d \ra^{S,M} \quad,
\ee
by varying the relative distance $\boldsymbol{d}$
at fixed total momentum $\boldsymbol{K}$, total spin $S$, and total magnetic number $M$ \cite{Hafez-Torbati2014,Hafez-Torbati2016,Knetter2003a, Knetter2003b,Knetter2000a}. The results for a bound state quickly
converge over the relative distance $\boldsymbol{d}$. The lower and the upper edge of the two-particle continuum
are easily computed from the analytical relation for the one-particle dispersion \cite{Knetter2003a}.

In any practical calculation of an interacting model the flow equations need to be truncated. This defines the approximation of the method. We truncate
the flow equations based on powers of an expansion paramater, targeting up to the two-QP sector as introduced in Ref. \cite{Krull2012}.
This provides a set of flow equations necessary and sufficient for the description of the targeted quantities up to a desired order.
While the perturbative solution of the flow equations leads to a high-order perturbative expansion for the targeted quantities, the numerical
integration of the flow equations---referred to as the directly evaluated enhanced perturbative CUT (deepCUT)---yields a renormalization
method, which can be regarded as a highly sophisticated extrapolation of a perturbative series \cite{Krull2012}.

We apply the deepCUT method to the low-energy Hamiltonian in Eq. \eqref{eq:ihm:qp:g} treating the hopping prefactors $t_x$ and $t_y$
as the expansion parameters. For the model with the staggered checkerboard potential, where the interchain coupling appears as the Bogoliubov term in Eq. \eqref{eq:ty:c:g}, both $t_x$ and $t_y$ are treated as first-order expansion parameters.
For the model with the staggered stripe potential, where the interchain coupling appears as the hopping term in Eq. \eqref{eq:ty:s:g}, $t_x$ is treated as a first-order and $t_y$ as a second-order expansion parameter. This allows the simplification rules developed in Ref. \cite{Hafez-Torbati2016} to be also applicable to the model with the stripe potential,
and is justified since our main focus here is weakly coupled chains. In addition, by treating $\mathcal{H}_{t_y}$ in Eq. \eqref{eq:ty:s:g}
as a second-order term, all the newly generated hopping terms in the effective model will be of even order and all the newly generated Bogoliubov terms will be of odd order. We will present the results obtained in the different orders of calculation.

The deepCUT method has already been applied to the 1D \cite{Hafez-Torbati2014,Hafez2015} and 2D \cite{Hafez-Torbati2016} IHM, where further technical details can be found. For the 1D model, where accurate data from different methods are available, the results obtained by the deepCUT for the energy gaps and the position of the first transition point agree very well with the DMRG findings \cite{Hafez-Torbati2014,Hafez2015}. It should be noted that the deepCUT also provides access to the momentum-resolved excitation spectrum and correctly identifies the nature of the intermediate phase in the 1D IHM already in the leading order of calculations \cite{Hafez-Torbati2014}.

\section{Results}

In this section, we reveal the presence of a singlet bound state in the excitation spectrum of weakly coupled ionic Hubbard chains for both the checkerboard and stripe potentials in the BI phase close to the quantum critical point. For both potential patterns, the minimum of this singlet bound state occurs at the total momentum $\K=\Pi$ defining the lowest excitation gap in the system. Upon increasing the Hubbard interaction, this bosonic excitation condenses at a transition point. We describe the condensed phase using a BCS-type mean-field theory and demonstrate explicitly the emergence of a staggered VBS state. As the isotropic limit is approached, the minimum of the singlet bound state
moves from $\K=(\pi,\pi)$ to $(0,0)$ for the checkerboard potential, while for the stripe potential the singlet bound state disappears entirely from the spectrum.

\begin{figure}[t]
  \centering
  \includegraphics[width=0.9\columnwidth,angle=0]{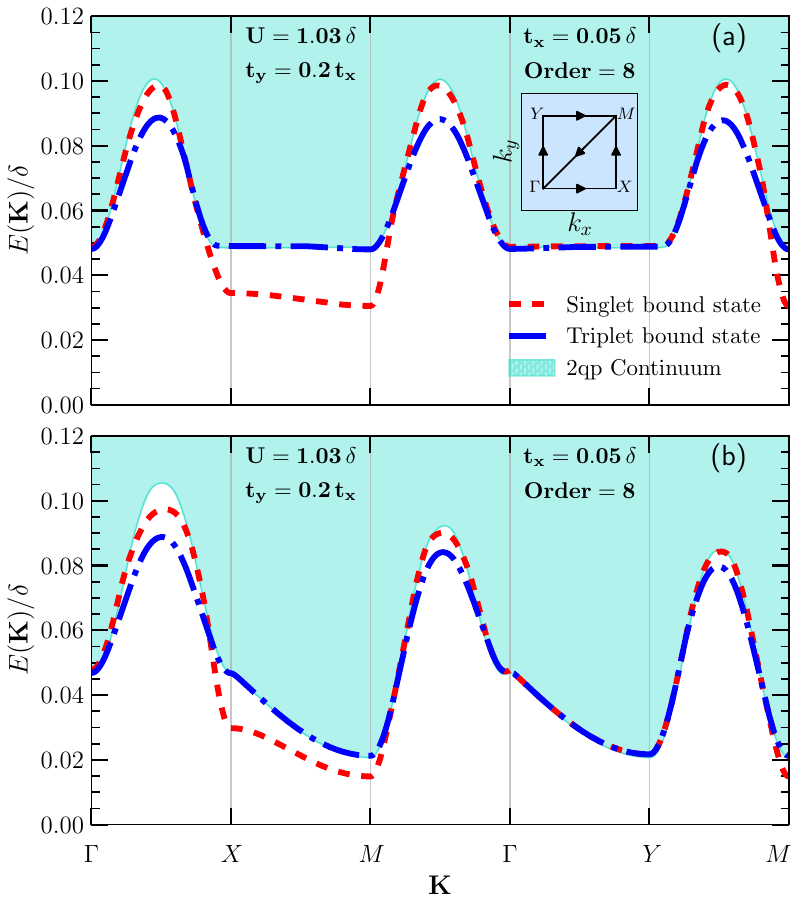}
  \caption{Excitation spectrum of the quasi-1D ionic Hubbard model plotted along the high-symmetry lines, as indicated in the inset, with
  the staggered checkerboard (a) and the staggered stripe (b) potential. The results are for the model parameters $U=1.03\delta$,
  $t_x=0.05\delta$, and $t_y=0.2t_x$. The order of the calculation is 8.}
  \label{fig:spectrum}
\end{figure}

Figure \ref{fig:spectrum} displays the excitation spectrum of the quasi-1D IHM along the high-symmetry lines, as depicted in the inset, for the checkerboard potential in Fig. \ref{fig:spectrum}(a) and for the stripe potential in Fig. \ref{fig:spectrum}(b). We use
the same model parameters $t_x=0.05\delta$, $U=1.03\delta$, and $t_y=0.2t_x$ in both panels. The results in the $\Gamma$-$X$ region resemble the excitation spectrum of the 1D model, where the minimum of the singlet bound state at the total momentum $k=\pi$ vanishes at the first transition point stabilizing the spontaneously
dimerized insulator \cite{Hafez-Torbati2014}. The completely flat excitation bands of independent ionic Hubbard chains in the $X$-$M$ region become dispersive upon introducing the interchain coupling $t_y$, with the minimum of the singlet bound state appearing at the total momentum $\K=\Pi$ for both potential patterns. The larger dispersion in the $X$-$M$ region for the stripe potential, in contrast to the
checkerboard potential, is due to the absence of the staggered potential in the $y$ direction.

The results in Fig.~\ref{fig:spectrum} are for order 8, which is the highest accessible order for the given model parameters, without divergence in the flow equations. The excitation spectrum remains qualitatively the same at all orders of the deepCUT calculations.
At high orders, the results indicate quantitative accuracy,
as can be seen from the data at different orders provided in Appendix~\ref{ap:cut}.

The minimum of the two-particle continuum defines the charge gap $\Delta_c$, which is the energy needed to create an electron and a hole independent of each other in the system. The minima of the singlet and triplet bound states define the singlet gap $\Delta_s$ and the triplet gap $\Delta_t$, respectively. In contrast to the charge gap, they capture binding effects and hence are always equal to or smaller than the charge gap. The different gaps are given by
\begin{subequations}
 \begin{align}
  \Delta_c&= E_0(N+1)+E_0(N-1)-2E_0(N) \ , \\
  \Delta_s&=E_1(N,S=0)-E_0(N) \ , \\
  \Delta_t&=E_1(N,S=1)-E_0(N) \ ,
 \end{align}
\end{subequations}
where $E_0(N)$ stands for the energy of the ground state with the total electron number $N$, and $E_1(N,S)$ for the energy of the first excited state with the total electron number $N$ and the total spin $S$. The vanishing of a gap signals the transition to a new phase. Within the accuracy of our results, we find the triplet gap equals the charge gap in the BI phase, as is apparent from Fig.~\ref{fig:spectrum}. The singlet gap corresponds to the excitation energy of the singlet bound state at $\K=\Pi$.

\begin{figure}[t]
  \centering
  \includegraphics[width=0.92\columnwidth,angle=0]{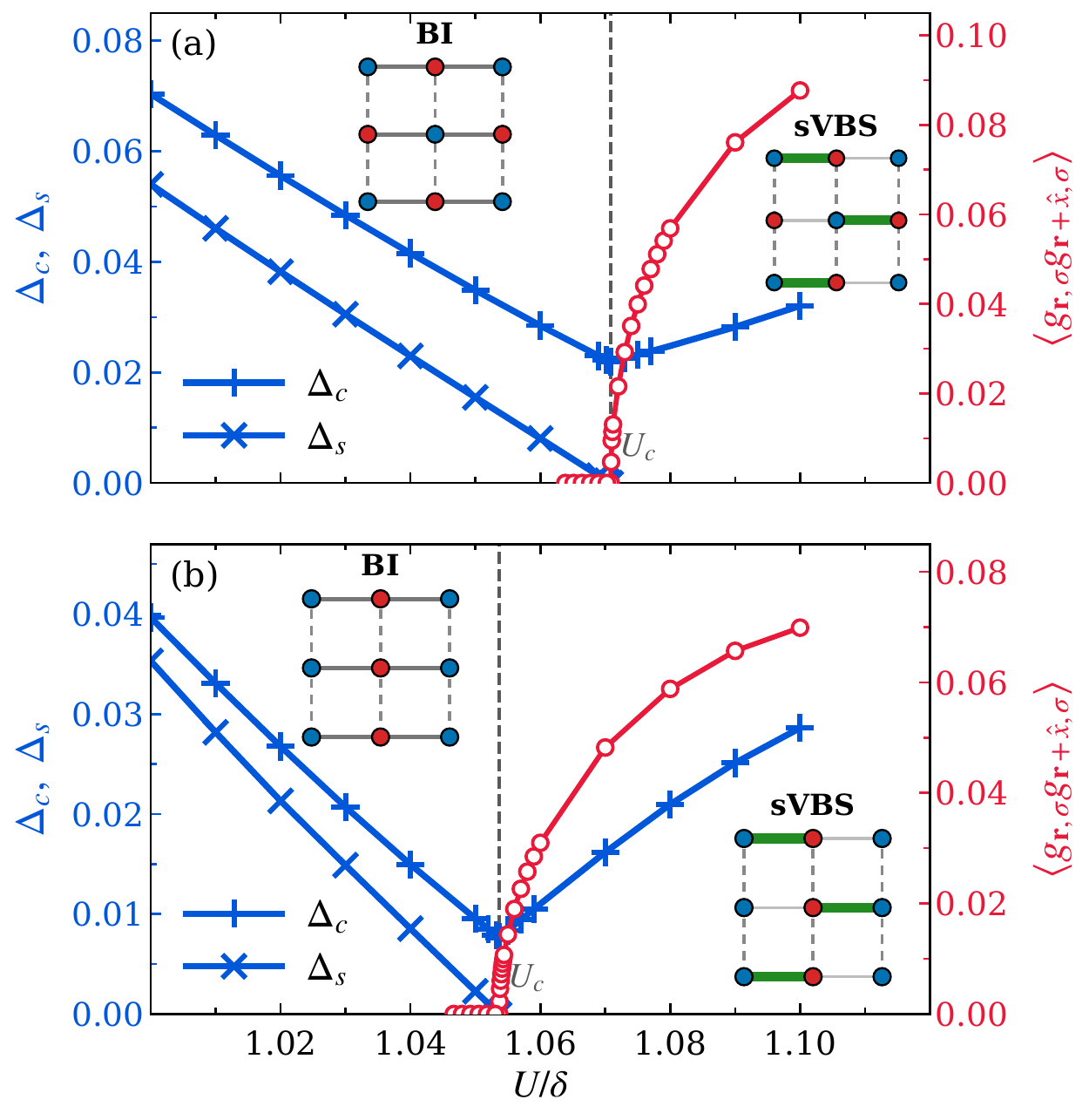}
  \caption{The charge gap $\Delta_c$ and the singlet gap $\Delta_s$ versus the Hubbard interaction $U$ for (a) the
  staggered checkerboard potential and (b) the staggered stripe potential. The real-space pairing amplitude
  $\la \gdag_{\r,\sigma} \gdag_{\r+\hat{x},\sigma} \ra$
  onsets precisely where the singlet gap vanishes and the transition from the band insulator (BI)
  to the staggered valence bond solid (sVBS) state occurs. The results are for the model parameters $t_x=0.05\delta$ and $t_y=0.2t_x$.
  The order of the deepCUT calculations is 8.}
  \label{fig:mft}
\end{figure}

Upon increasing the Hubbard interaction in the BI phase, the singlet gap and the charge gap decrease. The singlet gap closes at a transition point with the charge gap remaining finite, as can be seen from Fig.~\ref{fig:mft}. Figure~\ref{fig:mft}(a) corresponds to the staggered checkerboard potential and Fig.~\ref{fig:mft}(b) to the staggered stripe potential. The same model parameters $t_x=0.05\delta$ and $t_y=0.2t_x$ are used in both figures.
The order of the deepCUT calculations is 8.
We emphasize that it is the singlet gap that softens at the transition point, independent of the calculation order; see Appendix~\ref{ap:cut}.

Beyond the transition point, the vacuum of QPs is no longer the true ground state of the system. Instead, a macroscopic number of singlet bound states at $\K=\Pi$ condense in the ground state. The paramagnetic nature and the dimerization pattern of the Bose-Einstein condensate can be inferred from the spin and momentum of this collective excitation. The singlet bound state at $\K=\Pi$ can be described by the bosonic creation operator
\be
\label{eq:singlet}
b^\dagger_{\Pi} = \frac{1}{\sqrt{N}} \sum_{\r} \! e^{i\Pi \cdot \r}
\frac{1}{\sqrt{2}}\sum_\sigma \gdag_{\r,\sigma} \gdag_{\r+\hat{x},\sigma}  + \cdots
\ee
where the contribution from the relative distance $\boldsymbol{d}=\hat{x}$ is assumed to be the dominant term due to the binding between the QPs along the chain direction. In the condensed phase, $\frac{1}{\sqrt{N}} \la b^\dagger_{\Pi} \ra \neq 0$, which suggests
\be
\frac{1}{N}\sum_{\r} (-1)^{x+y} \la \gdag_{\r,\sigma}\gdag_{\r+\hat{x},\sigma}+{\rm H.c.}\ra \neq 0 \ ,
\ee
which is the order parameter of the staggered VBS state, see Eq.~\eqref{eq:vbs}.

Using a BCS-type mean-field theory we demonstrate explicitly the emergence of the staggered VBS state as the
condensate of the singlet bound state at the total momentum $\K=\Pi$. We perform a Hartree-Fock-Bogoliubov decoupling
of the effective Hamiltonian derived from the deepCUT, assuming
different Bogoliubov expectation values $\la \gdag_{\r,\sigma} \gdag_{\r+\hat{x},\sigma} \ra$
on the even ($x+y$ even) and the odd ($x+y$ odd) sublattices.
The details of the mean-field theory are provided in Appendix \ref{ap:mft}.
One notes that our mean-field analysis is exact in the BI phase since the deepCUT has already
mapped the ground state of the system to the vacuum of QPs. It becomes an approximation as the system enters the condensed phase.
However, the approximation is controlled by the density of condensed bosons, which remains small
near the transition point.

The zero expectation values of the normal-ordered operators in the BI phase become finite as the singlet gap
vanishes and the system enters the new phase. We find the Bogoliubov expectation values
$\la \gdag_{\r,\sigma} \gdag_{\r+\hat{x},\sigma} \ra$ on the even and odd sublattices differ by a minus
sign. There are two degenerate solutions corresponding to the Bogoliubov expectation value on a
given sublattice being either positive or negative. The order parameter of the staggered VBS state is determined
by the pairing amplitude $\la \gdag_{\r,\sigma} \gdag_{\r+\hat{x},\sigma} \ra$, which is plotted versus $U$ in Fig. \ref{fig:mft}.
The fact that the pairing amplitude onsets precisely where the singlet gap vanishes leaves no doubt that the condensed phase is indeed the staggered VBS state.

The staggered VBS has been less common and less known than its columnar and plaquette counterparts \cite{Xu2011,Ferrari2020,Morita2015,Singh1999a}. The staggered VBS has already been identified in the purely theoretical dimer \cite{Moessner2001} and $J$-$Q$ \cite{Sen2010,Zhao2020,Ogino2021} models and has also been proposed to appear in frustrated spin systems on the honeycomb structure \cite{Mulder2010,Albuquerque2011,Ganesh2013}. In contrast to these spin models, the charge degrees of freedom contribute to the low-energy physics in our current model. The non-uniform charge distribution due to the staggered potential and the spontaneous dimerization of the staggered VBS lead to a spontaneous polarization in the system. Schematic representations of the staggered VBS with the checkerboard and stripe potentials are provided as insets in Figs.~\ref{fig:mft}(a) and (b), respectively. The polarizations of neighboring chains are parallel for the checkerboard potential, leading to ferroelectric order, and antiparallel for the stripe potential, leading to antiferroelectric order. Both the ferroelectric and antiferroelectric orderings between neighboring chains have been experimentally reported in TTF-based complexes \cite{Horiuchi2003,Horiuchi2015}.

\begin{figure*}[t]
  \centering
  \includegraphics[width=0.9\textwidth,angle=0]{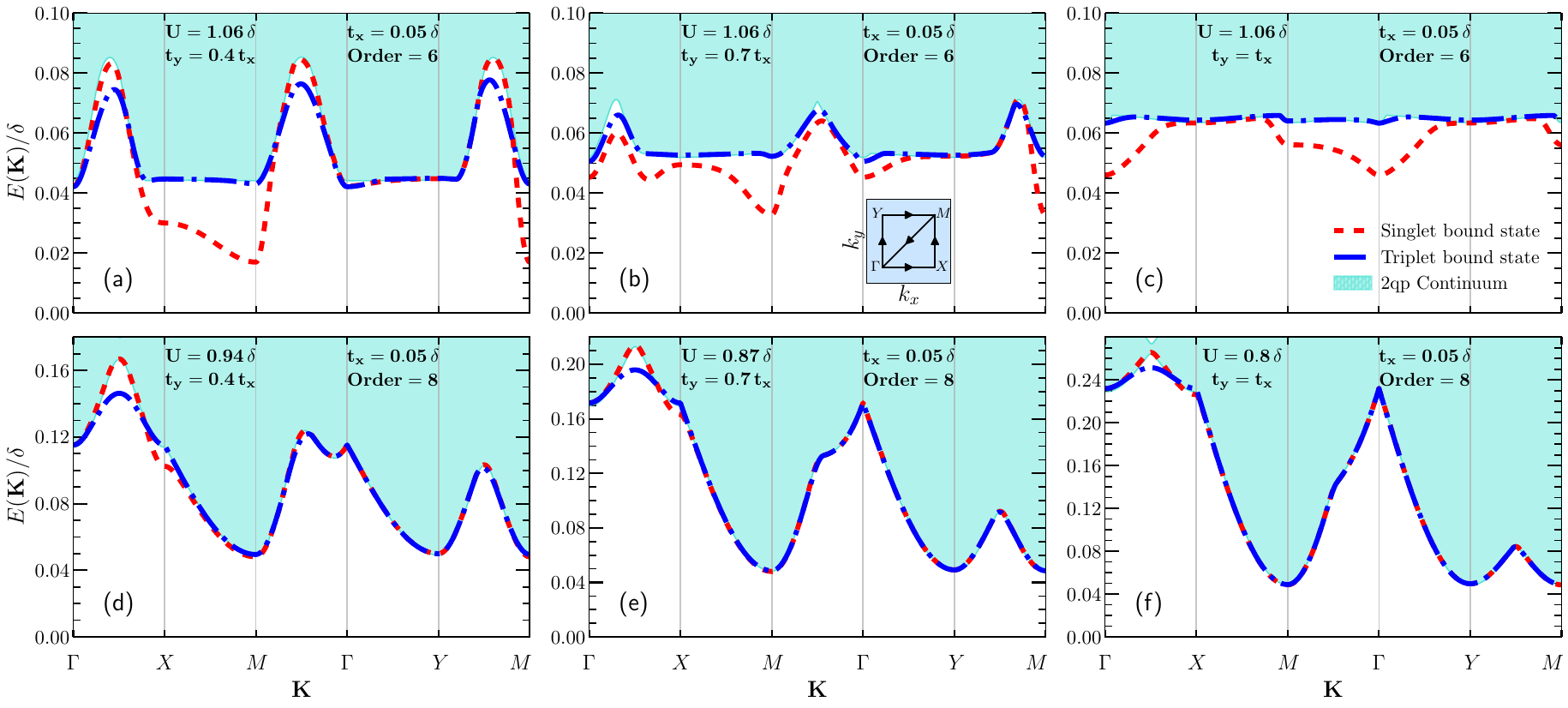}
  \caption{Momentum-resolved excitation spectrum of the quasi-1D ionic Hubbard model with the staggered checkerboard potential (a-c) and the staggered stripe potential (d-f) for different values of the interchain coupling $t_y=0.4$, $0.7$, and $1.0t_x$. The intrachain coupling is given by $t_x=0.05\delta$. The results for the checkerboard potential are for the fixed Hubbard interaction $U=1.06\delta$. The results for the stripe potential in (d-f) are for different values of the Hubbard interaction. This is because, as $t_y$ is increased, the transition point for the stripe potential shifts rather considerably to smaller values of $U$. We have chosen the different values of $U$ in (d-f) such that the gap remains almost the same. The order of the deepCUT calculations for the checkerboard potential is $6$ and for the stripe potential is $8$, which are the highest orders we can reach without divergence in the flow equations in the isotropic limit.}
  \label{fig:iso}
\end{figure*}

So far our analysis has been limited to weakly coupled chains, where we find the singlet bound state at the total momentum $\K=\Pi$ defining the lowest excitation for both the checkerboard and stripe potential patterns. However, the two potential patterns show qualitatively different excitation spectra as the isotropic lattice limit is approached. We have plotted the momentum-resolved excitation spectrum of the checkerboard potential in Figs.~\ref{fig:iso}(a-c) and of the stripe potential in Figs.~\ref{fig:iso}(d-f) for the different interchain couplings $t_y=0.4$, $0.7$, and $1.0t_x$ with $t_x=0.05\delta$. The results for the checkerboard potential are for the fixed Hubbard interaction $U=1.06\delta$. For the results of the stripe potential in Figs.~\ref{fig:iso}(d-f), we have used different values of $U$ because the position of the transition point shifts rather considerably to smaller values of $U$ as the interchain coupling $t_y$ is increased. The different values of $U$ are chosen such that the gap remains almost the same as $t_y$ is increased. The order of the deepCUT calculations for the checkerboard potential is $6$ and for the stripe potential is $8$. These are the highest orders we can reach in each case without divergence in the flow equations in the isotropic limit. We emphasize that the momentum-resolved excitation spectrum remains qualitatively the same at all orders of the deepCUT calculations.

For the checkerboard potential in Figs.~\ref{fig:iso}(a-c), the singlet bound state persists to the isotropic limit, with its minimum moving from the $M$ point to the $\Gamma$ point for $t_y \gtrsim 0.8 t_x$. This is consistent with the previous analysis of the isotropic 2D IHM with the checkerboard potential, which finds the minimum of the singlet bound state at the $\Gamma$ point \cite{Hafez-Torbati2016}. The condensation of the singlet bound state at the $\Gamma$ point is shown to result in a $d$-wave bond order phase breaking the $90^\circ$ rotational symmetry of the isotropic lattice \cite{Hafez-Torbati2016}.

In contrast to the checkerboard potential, the singlet bound state present at weak interchain coupling for the stripe potential in Fig.~\ref{fig:spectrum}(b) quickly disappears as the interchain coupling is increased in Figs.~\ref{fig:iso}(d-f). Except for a triplet bound state in a narrow momentum region, no bound state lies below the continuum in the isotropic limit. The charge gap defines the lowest excitation in the system. The vanishing of the charge gap upon increasing the Hubbard interaction is expected to stabilize a metallic phase. The phase diagram of the isotropic 2D IHM with the stripe potential has not yet been addressed in the literature. We leave an explicit analysis of the nature of the intermediate phase and the mapping out of the full phase diagram of the 2D IHM with the stripe potential for future research.

\section{Summary and outlook}
Employing the deepCUT method, we have addressed the momentum-resolved excitation spectrum of the quasi-1D IHM for both the staggered checkerboard and the staggered stripe potential patterns in the BI phase close to the quantum critical point. For weakly coupled chains, we identify a singlet bound state in the excitation spectrum whose minimum at the total momentum $\K=\Pi$ defines the lowest excitation in the system for both potential patterns. We describe the condensation of this singlet excitation upon increasing the Hubbard interaction using a BCS-type mean-field theory and demonstrate explicitly the emergence of a staggered VBS state. The spontaneous dimerization and the non-uniform charge distribution lead to ferroelectric order for the staggered checkerboard potential and to antiferroelectric order for the staggered stripe potential. Organic charge-transfer compounds have been experimentally reported to exhibit both ferroelectric and antiferroelectric orderings between neighboring chains \cite{Horiuchi2003, Horiuchi2015}.

\begin{figure*}[t]
  \centering
  \includegraphics[width=0.9\textwidth,angle=0]{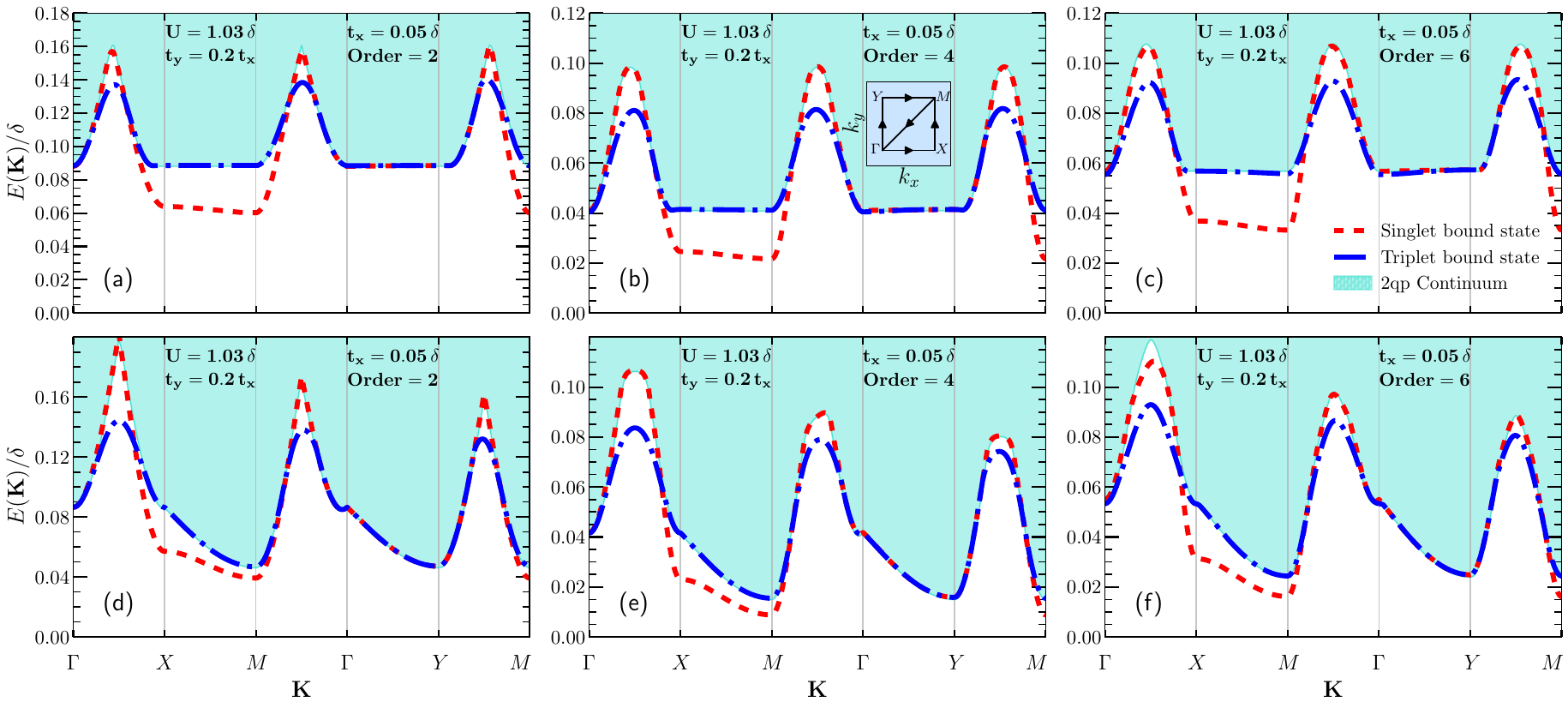}
\caption{Momentum-resolved excitation spectra of the quasi-1D ionic Hubbard model at different orders of the deepCUT calculations for the staggered checkerboard potential (a--c) and the staggered stripe potential (d--f). The panels from left to right correspond to orders 2, 4, and 6, respectively. The model parameters are fixed to $U=1.03\delta$, $t_x=0.05\delta$, and $t_y=0.2t_x$. For both potential patterns, the excitation spectra retain the same qualitative features as the results presented in Fig.~\ref{fig:spectrum}.}
\label{fig:app:spectrum}
\end{figure*}

A particularly interesting direction for future work is the transition from the staggered VBS to the N\'eel AF phase upon further increasing the Hubbard interaction. According to Landau theory, a continuous transition between phases that spontaneously break different symmetries is not allowed, but rather an intermediate region appears in which the order parameters of both phases are non-zero. This points to the emergence of a multiferroic state between the staggered VBS and the N\'eel AF phase. Another scenario, going beyond Landau theory, is a direct continuous transition between the staggered VBS and the N\'eel AF phase, dubbed a deconfined quantum critical point, which is characterized by deconfined spinons coupled to an emergent gauge field \cite{Senthil2004}.

As the isotropic lattice limit is approached, we find that the two potential patterns represent qualitatively different excitation spectra. For the checkerboard potential, the singlet bound state persists up to the isotropic limit, with its minimum moving from the total momentum $\K=(\pi,\pi)$ to $(0,0)$, consistent with a previous analysis \cite{Hafez-Torbati2016}. For the stripe potential, however, the singlet bound state disappears, and the low-lying excitation spectrum is governed by the lower edge of the electron-hole continuum. The vanishing of the charge gap upon increasing the Hubbard interaction is expected to stabilize a metallic phase. An explicit analysis of the nature of the intermediate phase and a complete mapping of the phase diagram of the 2D IHM with the stripe potential are left for future research.

%

\appendix
\section{Excitation Spectrum and Gaps at Different Orders}
\label{ap:cut}
In this appendix, we examine how the excitation spectra and the various gaps depend on the order of the deepCUT calculation. Figures~\ref{fig:app:spectrum}(a--c) show the momentum-resolved excitation spectra for the staggered checkerboard potential at orders 2, 4, and 6, respectively. Figures~\ref{fig:app:spectrum}(d--f) show the corresponding spectra for the staggered stripe potential.
The model parameters are fixed to $U=1.03\delta$, $t_x=0.05\delta$, and $t_y=0.2t_x$.
As one can see, for both potential patterns, the spectra at all orders of the calculations retain the same qualitative features as the results presented in Fig.~\ref{fig:spectrum}. In particular, the triplet gap coincides with the charge gap, and the minimum of the singlet bound state occurs at the total momentum $\mathbf{K}=\Pi$, independent of the order of the calculation. The singlet gap softens at the transition point upon increasing the Hubbard interaction.

\begin{figure}[t]
  \centering
  \includegraphics[width=0.95\columnwidth,angle=0]{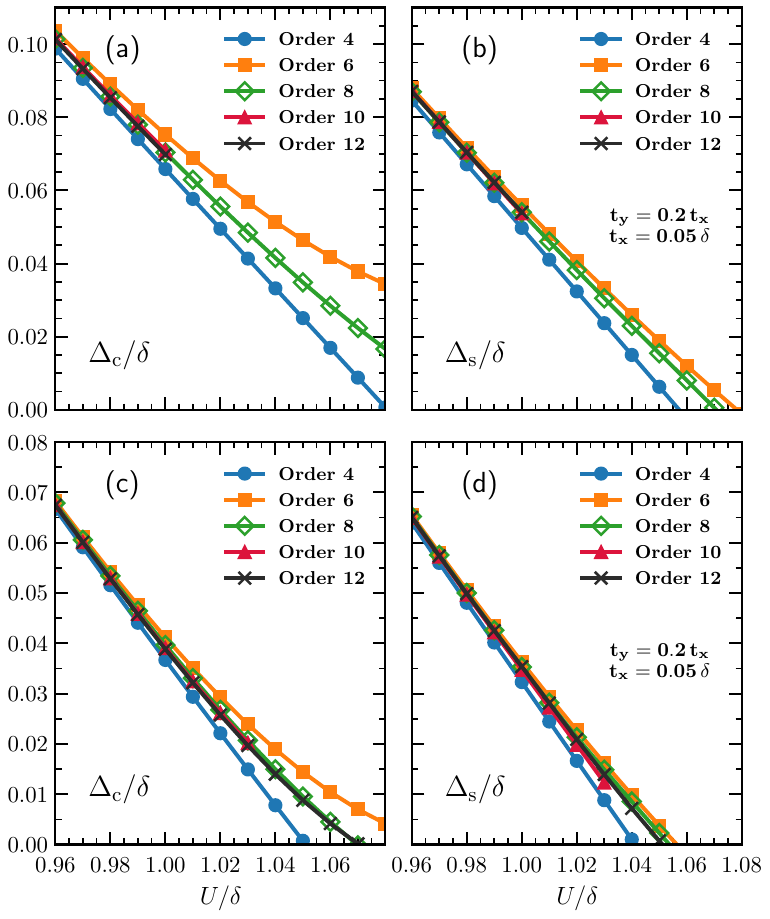}
  \caption{The charge gap $\Delta_c$ and the singlet gap $\Delta_s$ versus the Hubbard interaction $U$ at different orders for the staggered checkerboard potential (a,b) and for the staggered stripe potential (c,d). The results are for the model parameters $t_x=0.05\delta$ and $t_y=0.2t_x$. The absence of data beyond $U=1.00\delta$ at orders 10 and 12 in panels (a) and (b), and beyond $U=1.03\delta$ at order 10 in panels (c) and (d) is due to a divergence in the flow equations.}
  \label{fig:CE}
\end{figure}

We next examine the quantitative agreement between the results at different orders, focusing specifically on the charge gap and the singlet gap. Figure~\ref{fig:CE} shows the charge gap $\Delta_c$ and the singlet gap $\Delta_s$ versus the Hubbard interaction $U$ at different orders for the model parameters $t_y=0.2t_x$ and $t_x=0.05\delta$. The upper panels are for the staggered checkerboard potential, and the lower panels are for the staggered stripe potential. The absence of data beyond certain values of $U$ at some orders is due to a divergence in the flow equations. The convergence of the flow equations for the reported data for the checkerboard potential at orders 8 and 12 and for the stripe potential at order 12 requires explanation. To monitor the convergence of the flow equations, we compute the residual off-diagonality (ROD) defined as
\begin{equation}
\mathrm{ROD}(\ell)
=
\sqrt{\sum_i |\eta_i(\ell)|^2}\enspace,
\label{eq:ROD_def}
\end{equation}
where $\eta_i(\ell)$ denotes the coefficient of the $i$-th monomial in the generator \cite{Fischer2010}. In our calculations, the numerical integration is terminated when the ROD falls below the prescribed threshold of $10^{-8}$ \cite{Duffe2011}.

\begin{figure}[t]
  \centering
  \includegraphics[width=0.85\columnwidth,angle=0]{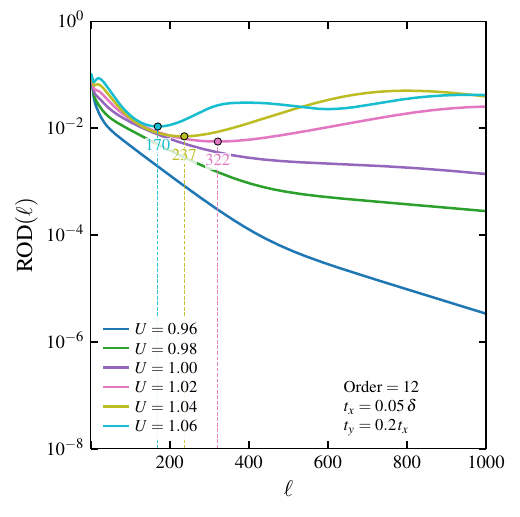}
  \caption{Residual off-diagonality (ROD) as a function of the flow parameter $\ell$ for the staggered stripe potential at order 12 for different values of the Hubbard interaction $U$. The results are for the intrachain hopping $t_x=0.05\delta$ and the interchain hopping $t_y=0.2t_x$.}
  \label{fig:ROD}
\end{figure}

Figure~\ref{fig:ROD} shows the ROD as a function of the flow parameter $\ell$ for the stripe potential at order 12 for different values of the Hubbard interaction $U$. Although very slowly, we observe a monotonic decrease of the ROD upon increasing $\ell$ for $U\leq 1.00\delta$. The ROD drops below $10^{-8}$ for sufficiently large values of $\ell$, not included in the figure. In contrast, for $U> 1.00\delta$ we find a non-monotonic behavior of the ROD, apart from the region at very small values of $\ell$. The results reported in Figs.~\ref{fig:CE}(c) and \ref{fig:CE}(d) at order 12 beyond $U=1.00\delta$ are obtained by stopping the flow parameter $\ell$ at the local minimum of the ROD, as indicated for $U=1.02$, $1.04$, and $1.06\delta$ in Fig.~\ref{fig:ROD}. The ROD for the checkerboard potential at order 8 beyond $U=1.01\delta$ and at order 12 beyond $U=0.92\delta$ displays a similar non-monotonic behavior, and the corresponding data reported in Figs.~\ref{fig:CE}(a) and \ref{fig:CE}(b) are also obtained by stopping the flow parameter $\ell$ at the local minimum of the ROD.
This procedure of stopping the flow parameter at the local minimum of the ROD has been used in previous CUT applications~\cite{Reischl2005}.

It should be mentioned that even the non-monotonic RODs discussed above finally drop below $10^{-8}$ for large enough values of $\ell$. However, the non-monotonic behavior makes the final effective Hamiltonian unreliable. For example, we find that such an effective Hamiltonian can break the degeneracy of the triplet bound states. We emphasize that the degeneracy of the triplet bound states is preserved to high accuracy for all the results presented in this paper.

The larger discrepancy between results at different orders in Fig.~\ref{fig:CE} as the transition point is approached stems from the divergence of the correlation length. Note that although the deepCUT works in the thermodynamic limit, the effective Hamiltonian retains only a finite range of hopping and interaction terms, determined by the order of the calculation. From the data in Fig.~\ref{fig:CE}, we  conclude quantitative agreement between the results at orders 8, 10, and 12.

\section{Mean-Field Description of the Singlet Bound State Condensation}
\label{ap:mft}

To describe the condensed phase, we analyze the effective Hamiltonian derived from the deepCUT using a BCS-type mean-field theory. Up to the quartic level, the deepCUT effective Hamiltonian has the general form
\begin{equation}
	H_{\mathrm{eff}} \simeq H_{0:0} + H_{1:1} + H_{2:2} \quad,
	\label{eq:heff_mf}
\end{equation}
where $H_{0:0}$ is proportional to the identity operator, $H_{1:1}$ describes the hopping processes, and $H_{2:2}$ captures the two-QP interactions. The range of hopping and interaction terms is limited by the order of the calculation \cite{Hafez-Torbati2014,Hafez-Torbati2016,Krull2012,Hafez-Torbati2017}. Contributions from three- and higher-QP interactions are considered negligible in Eq.~\eqref{eq:heff_mf}. We apply Wick's theorem to the effective Hamiltonian, treating the hardcore fermionic operators as standard fermionic operators. This is justified because close to the transition point, the density of QPs is very small.

As discussed in the main text, the condensation of the singlet bound state at the total momentum $\mathbf{K}=\Pi$ signals an instability of the BI phase towards the staggered VBS state. To account for the staggered dimerization pattern $(-1)^{x+y}$ (see Eq.~\eqref{eq:vbs}), we divide the lattice into two sublattices, $A$ and $B$, corresponding to even and odd values of $x+y$, respectively. In the following, we first treat the staggered checkerboard potential and then address the staggered stripe potential. The QP annihilation operator on sublattice $A$ is denoted by $a_{\mathbf{r},\sigma}$ and on sublattice $B$ by $b_{\mathbf{r},\sigma}$.

\subsection{Staggered Checkerboard Potential}
\label{subsec:checkerboard}

For the staggered checkerboard potential, the conservation of electron number allows nonzero hopping expectation values over the range $\mathbf{d}=n\hat{x}+m\hat{y}$ only for even values of $n+m$. The Bogoliubov expectation values are nonzero only for odd values of $n+m$. We assume sublattice-independent density and hopping expectation values, defining
\begin{align}
	X_{\mathbf{d}}
	&= \langle a^\dagger_{\mathbf{r},\sigma}
	a_{\mathbf{r}+\mathbf{d},\sigma}\rangle \nonumber \\
	&= \langle b^\dagger_{\mathbf{r},\sigma}
	b_{\mathbf{r}+\mathbf{d},\sigma}\rangle \quad,
\label{eq:checkerboard_normal}
\end{align}
which is considered independent of spin as we investigate paramagnetic phases.
We treat the Bogoliubov expectation values on the two sublattices separately
to allow for the emergence of the staggered VBS order. We define
\begin{subequations}
	\label{eq:checkerboard_anomalous}
	\begin{align}
		Y^A_{\mathbf{d}}
		&= \langle a^\dagger_{\mathbf{r},\sigma}
		b^\dagger_{\mathbf{r}+\mathbf{d},\sigma}\rangle \ ,
		\label{eq:checkerboard_anomalous_A} \\
		Y^B_{\mathbf{d}}
		&= \langle b^\dagger_{\mathbf{r},\sigma}
		a^\dagger_{\mathbf{r}+\mathbf{d},\sigma}\rangle \ ,
		\label{eq:checkerboard_anomalous_B}
	\end{align}
\end{subequations}
which are again assumed to be spin-independent as we focus on paramagnetic phases. We assume real expectation values in Eqs. \eqref{eq:checkerboard_normal} and \eqref{eq:checkerboard_anomalous}.
We also exploit the reflection symmetry about the $x$ axis, which implies
\begin{subequations}
	\label{eq:checkerboard_symmetry}
	\begin{align}
		X_{n\hat{x}-m\hat{y}}
		&= (-1)^m X_{n\hat{x}+m\hat{y}} \ ,
		\label{eq:checkerboard_symmetry_normal} \\
		Y^{A(B)}_{n\hat{x}-m\hat{y}}
		&= (-1)^m Y^{A(B)}_{n\hat{x}+m\hat{y}} \ ,
		\label{eq:checkerboard_symmetry_anomalous}
	\end{align}
\end{subequations}
where the prefactor $(-1)^m$ originates from the local gauge transformation.

Using the above symmetry considerations the mean-field Hamiltonian for the staggered checkerboard potential reads
	\begin{align}
	\label{eq:checkerboard_mf}
		H_{\mathrm{MF}}^{C}
		&= \frac{N}{2}\left(\varepsilon_0^A+\varepsilon_0^B\right) \nn \\
		&\quad + \sum_{\r\in A,\sigma}
		t_{{0}} a^\dagger_{\r,\sigma}a_{\r,\sigma} \nn \\
		&\quad + \sum_{\r\in B,\sigma}
		t_{{0}} b^\dagger_{\r,\sigma}b_{\r,\sigma}  \nn \\
		&\quad + \sum_{\r\in A,\sigma}
		\sum_{\substack{\mathbf{d}\in\mathcal{D}_h}}
		\left(t_{\mathbf{d}}a^\dagger_{\r,\sigma}
		a_{\r+\mathbf{d},\sigma}+\mathrm{H.c.}\right)  \nn \\
		&\quad + \sum_{\r\in B,\sigma}
		\sum_{\substack{\mathbf{d}\in\mathcal{D}_h}}
		\left(t_{\mathbf{d}}b^\dagger_{\r,\sigma}
		b_{\r+\mathbf{d},\sigma}+\mathrm{H.c.}\right)  \nn \\
		&\quad + \sum_{\r\in A,\sigma}
		\sum_{\mathbf{d}\in\mathcal{D}_B}
		\left(\Delta_{\mathbf{d}}^A a^\dagger_{\r,\sigma}
		b^\dagger_{\r+\mathbf{d},\sigma}+\mathrm{H.c.}\right)  \nn \\
		&\quad + \sum_{\r\in B,\sigma}
		\sum_{\mathbf{d}\in\mathcal{D}_B}
		\left(\Delta_{\mathbf{d}}^B b^\dagger_{\r,\sigma}
		a^\dagger_{\r+\mathbf{d},\sigma}+\mathrm{H.c.}\right) \ ,
	\end{align}
where $\mathcal{D}_h$ and $\mathcal{D}_B$ denote the sets of allowed displacement vectors for the hopping and Bogoliubov terms, respectively.
The parameters of the mean-field Hamiltonian $\varepsilon_{0}^A$, $\varepsilon_{0}^B$, $t_{{0}}$, $t_\mathbf{d}$, $\Delta_{\mathbf{d}}^A$, and $\Delta_{\mathbf{d}}^B$ are determined by the coefficients of the effective Hamiltonian derived from the deepCUT and the expectation values defined in Eqs.~\eqref{eq:checkerboard_normal} and \eqref{eq:checkerboard_anomalous}.

\begin{figure}[t]
	\centering
	\includegraphics[width=\columnwidth]{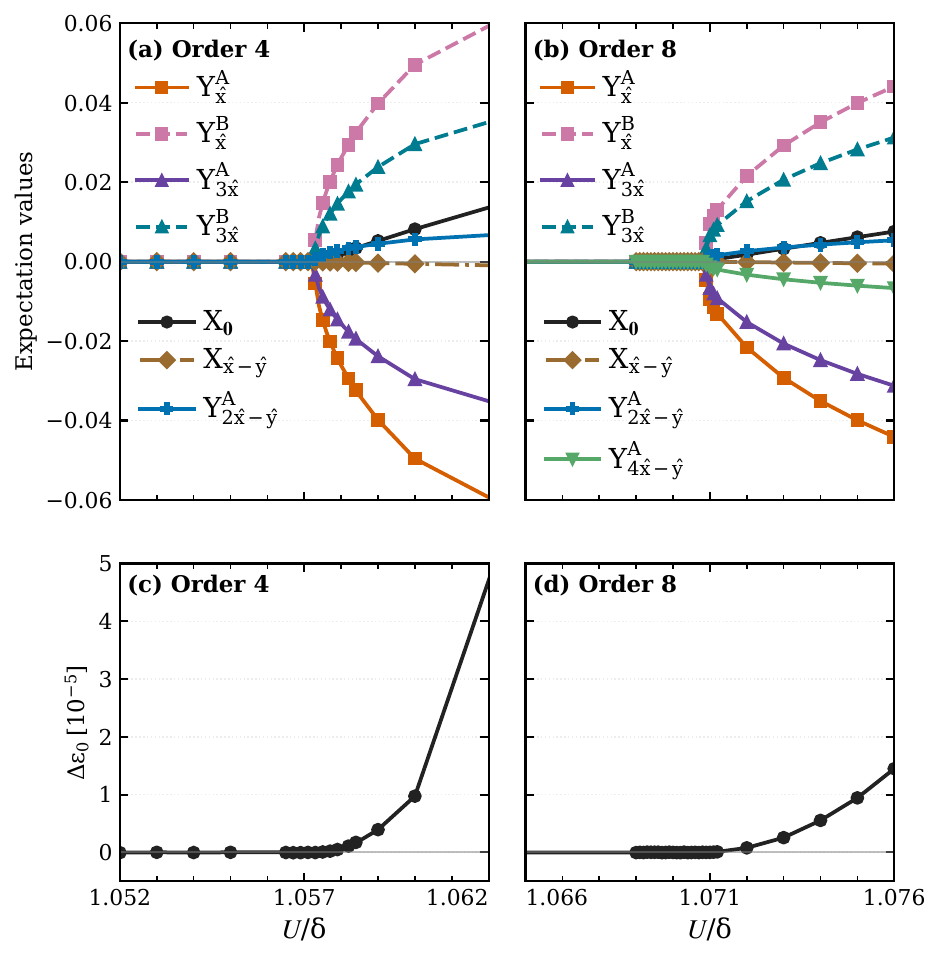}
	\caption{Mean-field expectation values (a,b) as defined in Eqs.~\eqref{eq:checkerboard_normal} and \eqref{eq:checkerboard_anomalous} and the condensation energies per lattice site (c,d) versus the Hubbard interaction $U$ at orders 4 and 8 of the deepCUT calculation for the staggered checkerboard potential with the model parameters $t_x=0.05\delta$ and $t_y=0.2t_x$.
		The condensation energy is defined as the energy difference between the vacuum of quasiparticles and the condensed phase, $\Delta \varepsilon_{0}:=\varepsilon_{0,\mathrm{vac}}-\varepsilon_0$. The positions of the transition points are fully consistent with the singlet gap closing points in Fig.~\ref{fig:CE}(b).}
	\label{fig:mf_checkerboard}
\end{figure}

The mean-field Hamiltonian in Eq.~\eqref{eq:checkerboard_mf} can be represented by a $2\times 2$ matrix in momentum space and is diagonalized using a Bogoliubov transformation. The self-consistent mean-field equations read
\begin{subequations}
	\label{eq:checkerboard_self_consistency}
	\begin{align}
		X_{\mathbf{d}}
		&= +\frac{1}{8\pi^2}
		\int_{\mathrm{FBZ}} d^2k\,
		\frac{\lambda_{\mathbf{k}}-A_{\mathbf{k}}}
		{\lambda_{\mathbf{k}}}
		\cos(\mathbf{k}\cdot\mathbf{d}) \ ,
		\label{eq:checkerboard_self_consistency_X}
		\\
		Y^{A(B)}_{\mathbf{d}}
		&=\mp \frac{1}{8\pi^2}
		\int_{\mathrm{FBZ}} d^2k\,
		\frac{\mathrm{Re}
			(e^{\pm i\mathbf{k}\cdot\mathbf{d}}B_{\mathbf{k}})}
		{\lambda_{\mathbf{k}}} \ ,
		\label{eq:checkerboard_self_consistency_Y}
	\end{align}
\end{subequations}
where the upper (lower) sign corresponds to sublattice $A$ ($B$), and the integration extends over the full Brillouin zone (FBZ), defined as $-\pi \leq k_x,k_y \leq \pi$. The functions $A_{\mathbf{k}}$, $B_{\mathbf{k}}$, and $\lambda_{\mathbf{k}}$ are given by
\begin{subequations}
	\label{eq:checkerboard_functions}
	\begin{align}
		A_{\mathbf{k}}
		&= t_{{0}} + 2
		\sum_{\substack{\mathbf{d}\in\mathcal{D}_h}}
		t_{\mathbf{d}}\cos(\mathbf{k}\cdot\mathbf{d}) \ ,
		\label{eq:checkerboard_Ak}
		\\
		B_{\mathbf{k}}
		&= \sum_{\mathbf{d}\in\mathcal{D}_B}
		\left[
		\Delta^A_{\mathbf{d}}e^{-i\mathbf{k}\cdot\mathbf{d}}
		-\Delta^B_{\mathbf{d}}e^{i\mathbf{k}\cdot\mathbf{d}}
		\right] \ ,
		\label{eq:checkerboard_Bk}
		\\
		\lambda_{\mathbf{k}}
		&= \sqrt{A_{\mathbf{k}}^2+|B_{\mathbf{k}}|^2} \ .
		\label{eq:checkerboard_lambda}
	\end{align}
\end{subequations}
The mean-field solution for some selected contractions is plotted versus the Hubbard interaction $U$ in Figs.~\ref{fig:mf_checkerboard}(a) and (b) for the deepCUT effective Hamiltonian at orders 4 and 8, respectively. The corresponding condensation energies per lattice site are depicted in Figs.~\ref{fig:mf_checkerboard}(c) and (d). The condensation energy is defined as the energy difference between the vacuum of QPs and the condensed phase,
$\Delta \varepsilon_{0}:=\varepsilon_{0,\mathrm{vac}}-\varepsilon_0$.
The results are for the model parameters $t_x=0.05\delta$ and $t_y=0.2t_x$.
For both orders, the contractions onset precisely where the singlet gap in Fig.~\ref{fig:CE}(b) vanishes. This is also true for other orders, for which we have not presented the mean-field solutions. The Bogoliubov expectation values take opposite values on the two sublattices, $Y^A_{\mathbf{d}}=-Y^B_{\mathbf{d}}$, consistent with a nonzero staggered VBS order parameter in Eq.~\eqref{eq:vbs}.
We find that the Bogoliubov expectation values $Y^{A}_{m\hat{y}}$ and $Y^{B}_{m\hat{y}}$, which have no extent along the $\hat{x}$ direction, are zero within the tolerance of our mean-field convergence criterion.
There are two degenerate solutions to the mean-field equations corresponding to a sign change of the Bogoliubov expectation values. The Bogoliubov expectation values indicate square-root behavior near the transition points, as expected from mean-field theory. The positive condensation energy confirms an energy gain associated with the formation of the staggered VBS state.

\subsection{Staggered Stripe Potential}

Unlike the staggered checkerboard potential, where nonzero hopping expectation values are allowed only within a sublattice and nonzero Bogoliubov expectation values are allowed only between the two sublattices $A$ and $B$, for the staggered stripe potential both hopping and Bogoliubov expectation values are allowed within and between the two sublattices $A$ and $B$. This is because the bond order of the staggered VBS alternates as $(-1)^{x+y}$, while the staggered stripe potential varies as $(-1)^x$. We assume sublattice-independent density and hopping expectation values, defining
\begin{subequations}
	\label{eq:stripe_normal}
	\begin{align}
		X_{\mathbf{d}}
		&=\langle a^\dagger_{\r,\sigma}
		a_{\r+\mathbf{d},\sigma}\rangle
		\nonumber\\
		&=\langle b^\dagger_{\r,\sigma}
		b_{\r+\mathbf{d},\sigma}\rangle \quad ; \quad n+m \text{ even} \ ,
		\label{eq:stripe_normal_same}
		\\
		X_{\mathbf{d}}
		&=\langle a^\dagger_{\r,\sigma}
		b_{\r+\mathbf{d},\sigma}\rangle
		\nonumber\\
		&=\langle b^\dagger_{\r,\sigma}
		a_{\r+\mathbf{d},\sigma}\rangle  \quad ; \quad n+m \text{ odd} \ ,
		\label{eq:stripe_normal_different}
	\end{align}
\end{subequations}
where the displacement $\mathbf{d}=n\hat{x}+m\hat{y}$. Conservation of electron number restricts the hopping terms to even values of $n$.
We treat the Bogoliubov expectation values separately on the two sublattices to allow for the staggered VBS order. We define
\begin{subequations}
	\label{eq:stripe_anomalous}
	\begin{align}
		Y^A_{\mathbf{d}}
		&=\langle a^\dagger_{\r,\sigma}
		a^\dagger_{\r+\mathbf{d},\sigma}\rangle \quad ; \quad n+m \text{ even} \ ,
		\label{eq:stripe_anomalous_AA}
		\\
		Y^B_{\mathbf{d}}
		&=\langle b^\dagger_{\r,\sigma}
		b^\dagger_{\r+\mathbf{d},\sigma}\rangle \quad ; \quad n+m \text{ even} \ ,
		\label{eq:stripe_anomalous_BB}
		\\
		Y^A_{\mathbf{d}}
		&=\langle a^\dagger_{\r,\sigma}
		b^\dagger_{\r+\mathbf{d},\sigma}\rangle \quad ; \quad n+m \text{ odd} \ ,
		\label{eq:stripe_anomalous_AB}
		\\
		Y^B_{\mathbf{d}}
		&=\langle b^\dagger_{\r,\sigma}
		a^\dagger_{\r+\mathbf{d},\sigma}\rangle \quad ; \quad n+m \text{ odd} \ .
		\label{eq:stripe_anomalous_BA}
	\end{align}
\end{subequations}
Conservation of electron number allows Bogoliubov terms only for odd values of $n$.
The reflection symmetry about the $x$ axis reads
\begin{subequations}
	\begin{align}
		X_{n\hat{x}-m\hat{y}}
		&= (-1)^m X_{n\hat{x}+m\hat{y}} \ ,
\\
		Y^{A(B)}_{n\hat{x}-m\hat{y}}
		&= (-1)^m Y^{A(B)}_{n\hat{x}+m\hat{y}} \ ,
	\end{align}
\end{subequations}
where the prefactor $(-1)^m$ is due to the local gauge transformation. The expectation values in Eqs.~\eqref{eq:stripe_normal} and \eqref{eq:stripe_anomalous} associated with odd $m$ are purely imaginary, while those associated with even $m$ are real.

The mean-field Hamiltonian in the Bloch representation corresponds to a $4 \times 4$ matrix, which prevents an analytical diagonalization. However, some simplifications can be applied. In the self-consistent mean-field solution for the staggered checkerboard potential, the Bogoliubov expectation values on the different sublattices are found to differ by a minus sign, as can be seen from Fig.~\ref{fig:mf_checkerboard}. For the staggered stripe potential, we assume the same symmetry between the Bogoliubov expectation values on the different sublattices,
\begin{equation}
	\label{eq:stripe_anomalous_relation}
Y^B_{\mathbf{d}}=-Y^A_{\mathbf{d}} \ .
\end{equation}

Using the symmetry relations discussed above, the mean-field Hamiltonian for the staggered stripe potential in real space takes the form
\begin{align}
	H_{\mathrm{MF}}^{\mathrm{S}} &= \frac{N}{2}\left(\varepsilon_0^A + \varepsilon_0^B\right) \nonumber \\
	&\quad + \sum_{\mathbf{r}\in A,\sigma} t_0 a_{\mathbf{r},\sigma}^{\dagger} a_{\mathbf{r},\sigma}^\vpdag \nonumber \\
	&\quad + \sum_{\mathbf{r}\in B,\sigma} t_0 b_{\mathbf{r},\sigma}^{\dagger} b_{\mathbf{r},\sigma}^\vpdag \nonumber \\
	&\quad + \sum_{\mathbf{r}\in A,\sigma} \sum_{\mathbf{d}\in \mathcal{D}_h}
	\left( t_{\mathbf{d}}^\vpdag a_{\mathbf{r},\sigma}^{\dagger} a_{\mathbf{r}+\mathbf{d},\sigma}^\vpdag + \mathrm{H.c.} \right) \nonumber \\
	&\quad + \sum_{\mathbf{r}\in B,\sigma} \sum_{\mathbf{d}\in \mathcal{D}_h}
	\left( t_{\mathbf{d}}^\vpdag b_{\mathbf{r},\sigma}^{\dagger} b_{\mathbf{r}+\mathbf{d},\sigma}^\vpdag + \mathrm{H.c.} \right) \nonumber \\
	&\quad + i \sum_{\mathbf{r}\in A,\sigma} \sum_{\mathbf{d}\in \mathcal{D}_h'}
	\left( t_{\mathbf{d}}^\vpdag a_{\mathbf{r},\sigma}^{\dagger} b_{\mathbf{r}+\mathbf{d},\sigma}^\vpdag - \mathrm{H.c.} \right) \nonumber \\
	&\quad + i \sum_{\mathbf{r}\in B,\sigma} \sum_{\mathbf{d}\in \mathcal{D}_h'}
	\left( t_{\mathbf{d}}^\vpdag b_{\mathbf{r},\sigma}^{\dagger} a_{\mathbf{r}+\mathbf{d},\sigma}^\vpdag - \mathrm{H.c.} \right) \nonumber \\
	&\quad + \sum_{\mathbf{r}\in A,\sigma} \sum_{\mathbf{d}\in \mathcal{D}_B'}
	\left( \Delta_{\mathbf{d}}^\vpdag a_{\mathbf{r},\sigma}^{\dagger} b_{\mathbf{r}+\mathbf{d},\sigma}^{\dagger} + \mathrm{H.c.} \right) \nonumber \\
	&\quad - \sum_{\mathbf{r}\in B,\sigma} \sum_{\mathbf{d}\in \mathcal{D}_B'}
	\left( \Delta_{\mathbf{d}} b_{\mathbf{r},\sigma}^{\dagger} a_{\mathbf{r}+\mathbf{d},\sigma}^{\dagger} + \mathrm{H.c.} \right) \nonumber \\
	&\quad + i \sum_{\mathbf{r}\in A,\sigma} \sum_{\mathbf{d}\in \mathcal{D}_B}
	\left( \Delta_{\mathbf{d}}^\vpdag a_{\mathbf{r},\sigma}^{\dagger} a_{\mathbf{r}+\mathbf{d},\sigma}^{\dagger} - \mathrm{H.c.} \right) \nonumber \\
	&\quad - i \sum_{\mathbf{r}\in B,\sigma} \sum_{\mathbf{d}\in \mathcal{D}_B}
	\left( \Delta_{\mathbf{d}}^\vpdag b_{\mathbf{r},\sigma}^{\dagger} b_{\mathbf{r}+\mathbf{d},\sigma}^{\dagger} - \mathrm{H.c.} \right) \ ,
	\label{eq:stripe_real_space}
\end{align}
where $\mathcal{D}_h$ and $\mathcal{D}_h'$ denote the sets of allowed displacement vectors for the hopping terms within the same sublattice and between different sublattices, respectively, as in Eq.~\eqref{eq:stripe_normal} and the accompanying description. Similarly, $\mathcal{D}_B$ and $\mathcal{D}_B'$ are the sets of allowed displacement vectors for the Bogoliubov terms within the same sublattice and between different sublattices, respectively, as in Eq.~\eqref{eq:stripe_anomalous} and the accompanying description. The coefficients $t_0$, $t_{\mathbf{d}}$, and $\Delta_{\mathbf{d}}$ are defined to be real. The sublattice-alternating sign of the prefactors of the Bogoliubov operators in Eq.~\eqref{eq:stripe_real_space} stems from the symmetry relation~\eqref{eq:stripe_anomalous_relation}.

The broken translational symmetry in Eq.~\eqref{eq:stripe_real_space} can be restored using a local gauge transformation. We unify the representation of the QP operators on the two sublattices by introducing $f_{\r,\sigma}:=a_{\r,\sigma}$
for $\r\in A$ and $f_{\r,\sigma}:=b_{\r,\sigma}$ for
$\r\in B$. To eliminate the sublattice-alternating sign of the prefactors of the Bogoliubov operators, we perform the local gauge
transformation
\begin{equation}
	\label{eq:stripe_gauge}
	f_{\r,\sigma}^{\dagger}
	\rightarrow
	e^{i\frac{\pi}{2}(x+y)}e^{-i\frac{\pi}{4}}
	\tilde{f}_{\r,\sigma}^{\dagger} \ .
\end{equation}
The mean-field Hamiltonian in terms of $\tilde{f}_{\mathbf{r},\sigma}$ reads
\begin{align}
\label{eq:mfh:s:final}
	H_{\mathrm{MF}}^{\mathrm{S}} &= N\varepsilon_0
	+ \sum_{\mathbf{r},\sigma} t_0 \tilde{f}_{\mathbf{r},\sigma}^{\dagger} \tilde{f}_{\mathbf{r},\sigma}^\vpdag \nonumber \\
	&+\! \sum_{\mathbf{r},\sigma} \sum_{\mathbf{d}\in \mathcal{D}_h'}
	(-1)^{\frac{n+m-1}{2}} t_{\mathbf{d}} \left( \tilde{f}_{\mathbf{r},\sigma}^{\dagger} \tilde{f}_{\mathbf{r}+\mathbf{d},\sigma}^\vpdag + \mathrm{H.c.} \right) \nonumber \\
	&+\! \sum_{\mathbf{r},\sigma} \sum_{\mathbf{d}\in \mathcal{D}_h}
	(-1)^{\frac{n+m}{2}} t_{\mathbf{d}} \left( \tilde{f}_{\mathbf{r},\sigma}^{\dagger} \tilde{f}_{\mathbf{r}+\mathbf{d},\sigma}^\vpdag + \mathrm{H.c.} \right) \nonumber \\
	&+\! \sum_{\mathbf{r},\sigma} \sum_{\mathbf{d}\in \mathcal{D}_B'}
	(-1)^{\frac{n+m-1}{2}} \Delta_{\mathbf{d}} \left( \tilde{f}_{\mathbf{r},\sigma}^{\dagger} \tilde{f}_{\mathbf{r}+\mathbf{d},\sigma}^{\dagger} + \mathrm{H.c.} \right) \nonumber \\
	&+\! \sum_{\mathbf{r},\sigma} \sum_{\mathbf{d}\in \mathcal{D}_B}\!
	(-1)^{\frac{n+m}{2}} \Delta_{\mathbf{d}} \left( \tilde{f}_{\mathbf{r},\sigma}^{\dagger} \tilde{f}_{\mathbf{r}+\mathbf{d},\sigma}^{\dagger}\! + \mathrm{H.c.} \right) .
\end{align}
As for the staggered checkerboard potential, the mean-field Hamiltonian \eqref{eq:mfh:s:final}
in momentum space corresponds to a $2\times 2$ matrix and can be diagonalized using a Bogoliubov transformation.
\begin{figure}[t]
	\centering
	\includegraphics[width=\columnwidth]{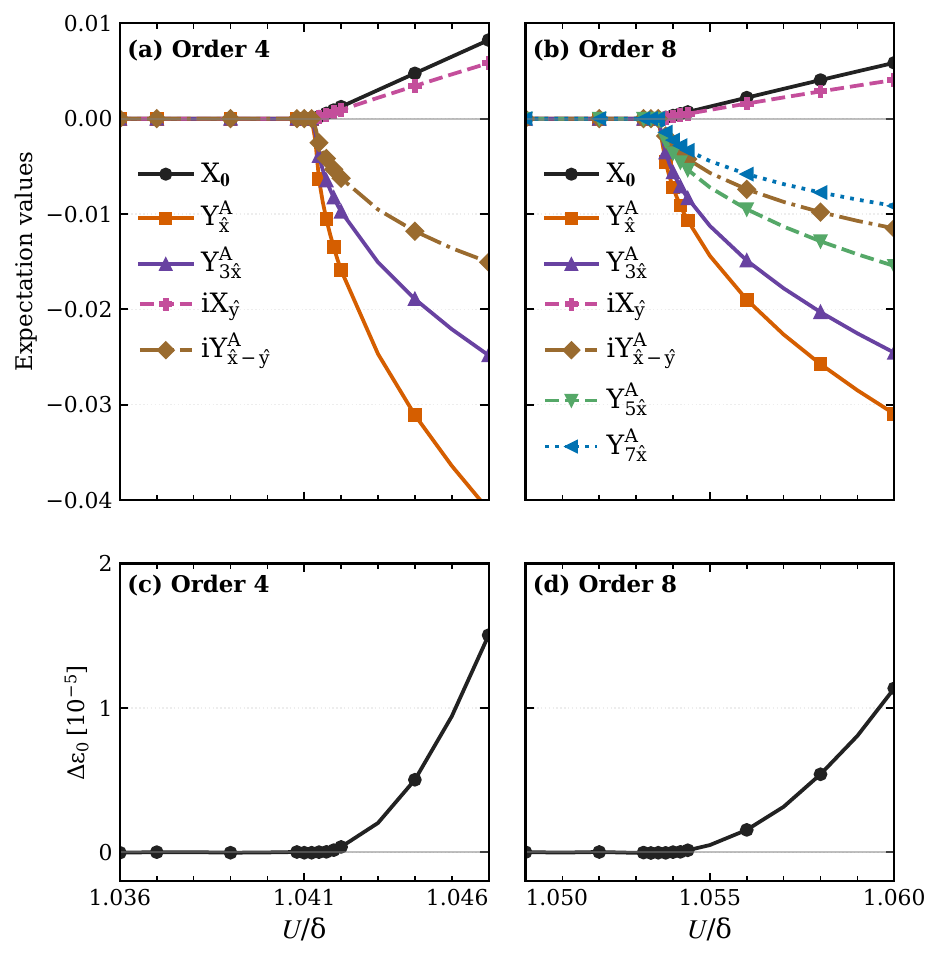}
	\caption{Mean-field expectation values  (a,b) as defined in Eqs.~\eqref{eq:stripe_normal} and \eqref{eq:stripe_anomalous} and the condensation energies per lattice site (c,d) versus the Hubbard interaction $U$ at orders 4 and 8 of the deepCUT calculation for the staggered stripe potential with the model parameters $t_x=0.05\delta$ and $t_y=0.2t_x$. The Bogoliubov expectation values obey the symmetry relation in Eq.~\eqref{eq:stripe_anomalous_relation}.
		The condensation energy is defined as the energy difference between the vacuum of quasiparticles and the condensed phase, $\Delta \varepsilon_{0}:=\varepsilon_{0,\mathrm{vac}}-\varepsilon_0$. The positions of the transition points precisely match the singlet gap closing points in Fig.~\ref{fig:CE}(d).}
	\label{fig:stripe_mf_orders}
\end{figure}
After some lengthy but standard calculations, we obtain the self-consistency equations
\begin{subequations}
	\label{eq:stripe_self_consistency}
						\begin{align}
X_{\mathbf{d}} &\!=\! \frac{(-1)^{\frac{n+m}{2}+m}}{8\pi^2} \!\int_{\mathrm{FBZ}} \!\!\!\!\!\!\! d^2k \left(\!1\! -\! \frac{A_{\mathbf{k}}}{\lambda_{\mathbf{k}}}\right) \cos(\mathbf{k}\!\cdot \!\mathbf{d}) \ , \\[7pt]
Y_{\mathbf{d}}^{A(B)} &\!=\! \mp \frac{i(-1)^{\frac{n+m}{2}}}{8\pi^2} \! \int_{\mathrm{FBZ}} \!\!\!\!\!\!\! d^2k \ \   \frac{\mathrm{Re}[B_{\mathbf{k}} e^{-i\mathbf{k}\cdot\mathbf{d}}]}{\lambda_{\mathbf{k}}} \ ,
						\end{align}
\end{subequations}
where the upper (lower) sign corresponds to sublattice $A$ ($B$). Note that the expectation values $X_{\mathbf{d}}$ and $Y_{\mathbf{d}}^{A(B)}$ are expressed in terms of $f_{\mathbf{r},\sigma}$, not $\tilde{f}_{\mathbf{r},\sigma}$.
The functions $A_{\mathbf{k}}$, $B_{\mathbf{k}}$, and $\lambda_{\mathbf{k}}$ are defined as
\begin{subequations}
	\label{eq:stripe_functions}
		\begin{align}
			A_{\mathbf{k}} = t_0 +2& \sum_{\mathbf{d} \in \mathcal{D}_h'} (-1)^{\frac{n+m-1}{2}} t_{\mathbf{d}} \cos(\mathbf{k}\cdot\mathbf{d})  \nonumber \\
			+ 2& \sum_{\mathbf{d} \in \mathcal{D}_h} (-1)^{\frac{n+m}{2}} t_{\mathbf{d}} \cos(\mathbf{k}\cdot\mathbf{d})
			\ , \\[3pt]
			B_{\mathbf{k}} = -2i &\sum_{\mathbf{d} \in \mathcal{D}_B'} (-1)^{\frac{n+m-1}{2}} \Delta_{\mathbf{d}} \sin(\mathbf{k}\cdot\mathbf{d}) \nonumber \\
			- 2i & \sum_{\mathbf{d} \in \mathcal{D}_B} (-1)^{\frac{n+m}{2}} \Delta_{\mathbf{d}} \sin(\mathbf{k}\cdot\mathbf{d}) \ , \\[3pt]
			\lambda_{\mathbf{k}} &= \sqrt{A_{\mathbf{k}}^2 + |B_{\mathbf{k}}|^2} \ .
		\end{align}
\end{subequations}
The solutions to the self-consistent mean-field equations in Eq.~\eqref{eq:stripe_self_consistency} for some selected expectation values are shown versus the Hubbard interaction $U$ in Figs.~\ref{fig:stripe_mf_orders}(a) and \ref{fig:stripe_mf_orders}(b) at orders 4 and 8 of the deepCUT calculations, respectively. Figures~\ref{fig:stripe_mf_orders}(c) and \ref{fig:stripe_mf_orders}(d) display the corresponding condensation energies. The results are for the model parameters $t_x=0.05\delta$ and $t_y=0.2t_x$. At each order of the deepCUT calculation, the position of the transition point obtained from the mean-field equations precisely matches the position where the singlet bound state in Fig.~\ref{fig:CE}(d) closes. This serves as a consistency check for the results. The nonzero Bogoliubov expectation values, together with the symmetry in Eq.~\eqref{eq:stripe_anomalous_relation}, confirm the staggered VBS as the condensate of the singlet bound state. The positive condensation energy corroborates that the condensed phase lies energetically below the vacuum of QPs.
\section*{References}

\end{document}